\documentclass[sigconf]{acmart}

\usepackage{enumitem}
\usepackage{xspace}
\usepackage{soul}
\newcommand{\eg}{\textit{e.g.}}

\newcommand{\etal}{\textit{et al.}\@\xspace}

\usepackage{booktabs}

\AtBeginDocument{%
  }
\setcopyright{rightsretained}
\copyrightyear{2025}
\acmYear{2025}
\acmDOI{10.1145/3663547.3759719}
\acmConference[ASSETS '25]{The 27th International ACM SIGACCESS Conference on Computers and Accessibility}{October 26--29, 2025}{Denver, CO, USA}
\acmBooktitle{The 27th International ACM SIGACCESS Conference on Computers and Accessibility (ASSETS '25), October 26--29, 2025, Denver, CO, USA}
\acmISBN{979-8-4007-0676-9/25/10}
\begin{document}

\title{Accessible Slide Presentation via Intelligent Real-time Editing: Insights from a Wizard-of-Oz Study}

\author{Azizul Haque}
\email{ahaque3@stevens.edu}
\orcid{0009-0004-4081-7442}
\affiliation{%
  \department{Department of Electrical and Computer Engineering}
  \institution{Stevens Institute of Technology}
  \city{Hoboken}
  \state{New Jersey}
  \country{USA}
}

\author{Jonggi Hong}
\email{jhong8@stevens.edu}
\affiliation{%
  \department{Department of Computer Science}
  \institution{Stevens Institute of Technology}
  \city{Hoboken}
  \state{New Jersey}
  \country{USA}
}

\begin{abstract}
Live presentations often pose accessibility challenges for blind and low vision (BLV) audiences due to limited verbal references to slide content. We propose a novel approach that introduces a short temporal buffer to the live stream, enabling the removal of redundant speech---such as filler phrases, repetitions, and side remarks---and the insertion of concise slide descriptions in the resulting gaps. To explore the effectiveness of this method, We conducted a Wizard-of-Oz-inspired study using pre-recorded videos that simulate real-time editing using edited presentation videos that included slide numbers, titles, and image descriptions. Four blind participants viewed both edited and unedited versions and shared their experiences in post-task interviews. Participants reported clearer transitions, better comprehension of slide content, and improved ability to mentally visualize slide layouts in the edited condition. We also analyze the types of removable speech and outline key design and technical challenges in building a real-time, automated version of the system. Our findings highlight the potential of near-real-time editing as a lightweight strategy to enhance the accessibility of live spoken content. While the study simulates live accessibility using pre-recorded content, it provides valuable insight into future real-time applications.

\end{abstract}



\maketitle

\section{Introduction}

Live presentations are a vital setting for sharing structured visual information, where slides often contain key content such as titles, diagrams, and images. For blind and low vision (BLV) audiences, however, much of this content remains inaccessible during the talk. While guidelines recommend presenters verbally describe visual materials and share accessible slide files in advance, these practices are inconsistently followed in real-world settings~\cite{fan2023improving, peng2021say}. As a result, BLV attendees often struggle to keep up with or comprehend the presentation’s full meaning, especially when important visual elements go undescribed or are presented too quickly.

To address this gap, recent research has explored interactive solutions that give screen reader users direct access to slide elements during live presentations~\cite{fan2023improving}. While effective, these approaches require active user interaction and can lead to overlapping audio streams, increasing cognitive load. In parallel, work on accessible video description has investigated how to insert narration into constrained time windows without disrupting the source material. For example, the Rescribe system by Pavel \etal~\cite{pavel2020rescribe} helps authors author and automatically edit inline audio descriptions, using optimization and text shortening to fit them seamlessly within gaps in the original track. Their findings---that concise, well-placed descriptions improve understanding while maintaining content flow---highlight the potential of timing-aware insertion techniques for live contexts.

Our work explores an alternative and complementary direction: can we improve BLV users’ access to slide content without requiring them to actively control a secondary interface during the talk? Instead of concurrent interaction, we propose a passive listening experience that remains synchronized with the presentation flow by introducing a short delay buffer. This delay creates a window to trim non-essential parts of the presenter’s speech, such as filler words, disfluencies, and repeated phrases, and reallocate the saved time to insert brief descriptions of slides at semantically appropriate moments (\eg, slide transitions). Unlike simple insertion into speech gaps, our system buffers and rearranges content to maintain coherence and timing while enriching the audio stream with slide information.

To explore the feasibility and impact of this approach, we conducted a Wizard-of-Oz study in which a human editor simulated the delayed live stream by cutting redundant parts of a recorded talk and inserting descriptions of slide elements---such as the slide number, title, and visual summaries---at relevant moments. We then recruited blind participants to experience both the original and edited versions of the talk and provide feedback on their comprehension, preferences, and perceived accessibility.

Participants consistently reported that the edited presentations improved their ability to follow the talk, understand the structure of the slides, and form a mental model of the visual content. Compared to the unedited versions, the edited presentations received higher ratings for ease of comprehension. While one participant noted occasional timing overlaps, most found the pacing and integration of the descriptions smooth and non-disruptive. Our work lays the groundwork for future deployment in live settings through automated and real-time implementations.

Our contributions are threefold: (1) we propose a novel delay-buffered framework that creates time for accessible slide narration in live presentations by trimming redundant or non-essential speech;
(2) we conduct a Wizard-of-Oz study with blind participants to explore the feasibility and perceived benefits of this approach; and
(3) we identify key design and technical issues that must be addressed to build an automated system based on this approach.

\begin{figure*}
    \centering
    \includegraphics[width=0.8\textwidth]{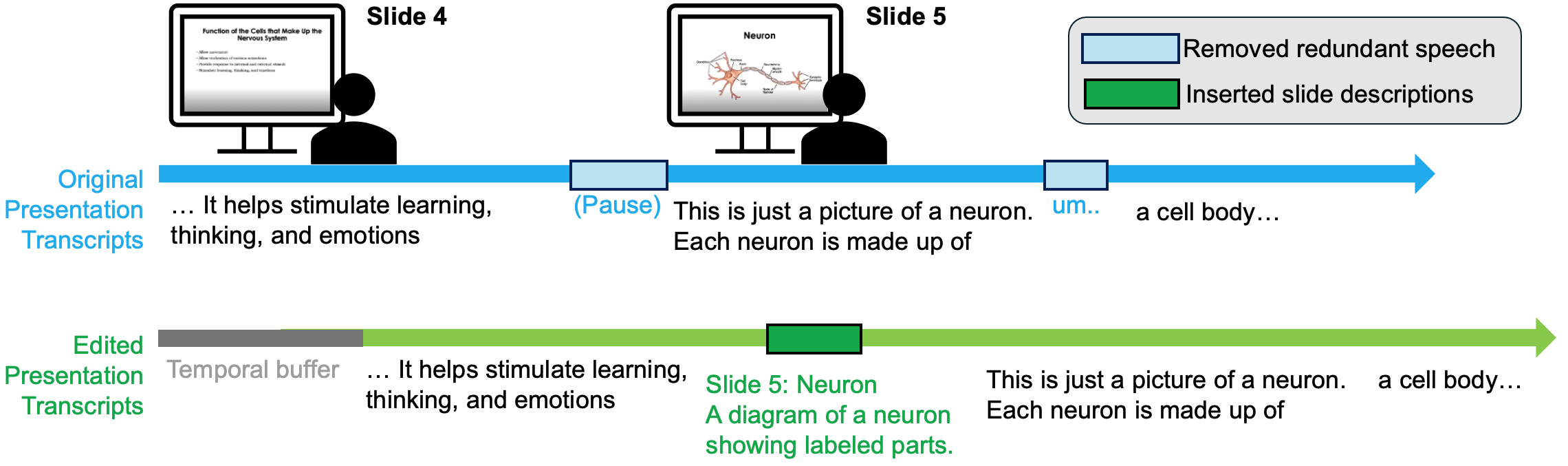}
    \caption{The system uses a short delay (gray) to identify and remove redundant segments of speech (blue texts), making room for inserting slide descriptions (green texts) aligned with presentation flow.}
    \label{fig:concept}
    \Description{A diagram comparing original and edited presentation transcripts for slides 4 and 5. At the top, the original transcript is shown as a blue line: “… It helps stimulate learning, thinking, and emotions” followed by a pause, then “This is just a picture of a neuron. Each neuron is made up of” with filler speech “um..” before “a cell body…”. Above this transcript, Slide 4 shows the title “Function of the Cells that Make Up the Nervous System,” and Slide 5 shows an image of a neuron with labeled parts. Blue boxes indicate removed redundant speech such as pauses and filler words. Below, the edited transcript is shown as a green line, starting with a short gray “temporal buffer,” then “… It helps stimulate learning, thinking, and emotions,” followed by a green box inserting “Slide 5: Neuron. A diagram of a neuron showing labeled parts.” The text continues: “This is just a picture of a neuron. Each neuron is made up of a cell body…”. A legend indicates blue boxes represent removed redundant speech and green boxes represent inserted slide descriptions.}
\end{figure*}

\section{Related Work}

\subsection{Accessing Slide Presentations}

Many efforts to improve slide presentation accessibility for BLV users have focused on guiding presenters to adopt accessible practices. Common recommendations include describing visual content aloud and distributing accessible slide materials in advance~\cite{ladner2017making}. However, empirical studies show that these guidelines are frequently neglected, and presenters often fail to provide sufficient descriptions of images, diagrams, or other visual slide elements~\cite{fan2023improving, peng2021say}. As a result, BLV audience members frequently miss key content during live talks.

To assist with compliance, tools have been developed to check slide accessibility features—such as verifying reading order and detecting missing alt-text~\cite{sato2006accessibility}. Others have explored automatic generation of image descriptions~\cite{bigham2006webinsight, gleason2020twitter, guinness2018caption} and accessibility enhancements for recorded presentation videos using OCR and vision APIs~\cite{peng2021say}. While these systems help make slides more accessible offline or asynchronously, they do not support real-time understanding during live presentations, especially when speaker pacing is fast or slide content is dense.

To reduce reliance on presenter behavior, more recent work has examined how to give BVI users direct control over accessing slide content during live presentations. Fan \etal~\cite{fan2023improving} introduced two prototypes that enabled users to independently explore on-slide content using keyboard navigation and spatial audio. Their study identified five key values for accessible slide interaction: prioritizing key information, reducing cognitive load, minimizing control effort, supporting independent exploration, and optionally encoding spatial layout. Although participants valued the ability to explore slides in parallel with the speaker, many found it challenging to manage overlapping audio streams, and the need for active navigation added cognitive load in time-constrained contexts.

\subsection{Near-Real-Time Editing for Communication and Accessibility}

Near-real-time editing has been successfully employed in domains such as broadcasting, live transcription, content moderation, and speech enhancement. In live media production, short delays (\eg, 5–60 seconds) are commonly used to enable dynamic interventions—such as censoring offensive language, skipping filler speech, or smoothing transitions—to optimize the viewer experience without disrupting continuity~\cite{engley2024being}. These practices illustrate how temporal buffering can serve as a lightweight yet powerful mechanism for restructuring live content in real time.

In the context of accessibility, short latency buffers have been shown to enhance the quality and intelligibility of live captions and sign language interpretation. By allowing slight delays, systems can deliver more accurate and contextually appropriate output~\cite{liu2023modeling, kushalnagar2014accessibility, cokely1986effects, lasecki2013warping}. Importantly, this added processing time does not significantly detract from users’ perceptions of timeliness or quality~\cite{krause2025conceptually}. These findings underscore how minimal buffering can unlock new opportunities for reformatting live content---whether through rephrasing, summarizing, or inserting critical annotations---before it reaches the end user.

\section{System Concept and Design Goals}
Figure~\ref{fig:concept} shows the system concept. Our system is designed to support live, audio-based access to slide presentations by:
\begin{itemize}[leftmargin=*]
    \item \textbf{Creating opportunity for narration:} Redundant speech segments are removed to reclaim time for slide descriptions.
    \item \textbf{Inserting contextual descriptions:} Slide information is inserted at semantically relevant points.
    \item \textbf{Maintaining flow:} The timing and structure of the presentation remain natural and coherent to ensure engagement.
\end{itemize}
This approach assumes minimal cooperation from presenters and requires no interaction from the user, supporting passive and inclusive access.

\section{Wizard-of-Oz Prototype and Implementation}
To evaluate the concept, we built a Wizard-of-Oz prototype in which a researcher manually edited four live presentation videos, removing redundant speech and inserting slide descriptions to simulate the intended system. Although inspired by the Wizard-of-Oz approach, our setup did not involve a live human wizard operating the system in real-time, but instead used pre-edited recordings to simulate automated behavior.

\textbf{Characterizing Redundant Speech.}
We analyzed presenters' speech and removed segments such as filler words ("um", "you know"), repeated statements, long pauses, and off-topic digressions. These segments occurred frequently between transitions or during elaborations, making them suitable insertion points.

The majority of the removed segments (75\%) consisted of pauses, including extended silences and filler vocalizations that naturally occur in spontaneous speech. Additional types of redundant content included non-essential remarks (10\%), such as side comments or speaker interactions with staff (e.g., ‘next slide, please’); repeated or extraneous words (5\% each), typically resulting from restarts, self-corrections, or rhetorical emphasis; and non-speaker sounds, such as background noise or incidental chatter, which also accounted for around 5\% of the removed audio.”

\textbf{Constructing Slide Descriptions.} We inserted two types of information in the slides mentioned as the most critical in a prior study~\cite{fan2023improving} to our videos as follows: the number and title of the slide, a brief description of visual elements (\eg, charts, images). Descriptions were inserted where they best supported the upcoming spoken content. The slide number and title were inserted just before a new slide was discussed. The descriptions of visual elements are inserted when the speaker starts to talk about them. Table~\ref{tab:timing_comparison} shows that removing redundant segments and inserting slide descriptions did not increase video duration; all edited videos were shorter than the original, preserving the presentation’s pace.

\begin{table*}[!htbp]

\centering
\caption{Timing comparison before and after editing presentation videos. `After Trim'' is duration after removing redundant speech. Final'' includes inserted slide descriptions. $\Delta$Time shows the difference from the original.}
\label{tab:timing_comparison}
\begin{tabular}{@{}llcccc@{}}
\toprule
\textbf{ID} & \textbf{Title} & \textbf{Orig.} & \textbf{After Trim} & \textbf{Final} & $\mathbf{\Delta}$\textbf{Time} \\ \midrule
VID1 & Student Satisfaction Before the Pandemic & 9m 37s & 7m 08s & 7m 18s & $-2$m $19$s \\
VID2 & Trial English Class Demo & 10m 01s & 9m 30s & 9m 42s & $-0$m $59$s \\
VID3 & How Prompt Injection Works in LLM & 10m 05s & 9m 20s & 9m 58s & $-0$m $47$s \\
VID4 & Muscle Relaxants and Pain Meds & 10m 00s & 9m 23s & 9m 57s & $-0$m $43$s \\ \bottomrule
\end{tabular}
\end{table*}

\section{Preliminary Study: Understanding the Impact}
We conducted a preliminary study to understand how our approach affects blind users’ comprehension and experience.

\subsection{Participants}
Four blind participants (3 male and 1 female) were recruited through community networks. They are 42 years old on average ($SD= 12.18$). One participant was fully blind, two had only light perception, and one was legally blind. None of the participants had previously received accessible slides or experienced presentations with audio slide descriptions. This study marked their first exposure to such materials.

\subsection{Procedure}
Each session began with a brief background interview to understand participants’ prior experience with presentations and slide content. Participants then watched two presentation videos under each condition---unedited and edited---with the order of conditions counterbalanced across participants. After each video, they participated in a short post-task interview to share their impressions, comprehension level, and perceived usefulness of the content. In total, each participant completed two post-task interviews per condition.

\subsection{Findings}
\textit{Improved Understanding of Slide Content.} 
In the unedited condition, participants struggled to grasp the content of the slides, often expressing uncertainty or confusion. Their responses reflected this challenge, with remarks such as ``not clear,'' ``maybe 20\%,'' and ``I was able to catch some.'' In contrast, the edited presentations---with inserted slide titles, numbers, and descriptions---led to a noticeable shift. Participants described them as ``clear,'' ``easy to follow,'' and ``helpful.'' This contrast was reflected in their ratings: all four participants rated their understanding of the edited slides as 4 or 5 out of 5, compared to just 1 or 2 for the unedited versions. These findings suggest that even brief, well-timed slide descriptions can substantially enhance comprehension for blind viewers.

\textit{Better Awareness of Slide Transitions.}
Slide transitions were often unclear in the original recordings. All participants noted that they could not tell when a slide changed or felt uncertain about the structure of the presentation. With the edited videos, every participant explicitly stated that transitions were easier to detect. The inserted slide numbers and titles provided a clear signal of topic shifts, helping them stay oriented throughout the talk.

\textit{Comfort and Cognitive Load.}
Participants generally found the inserted slide descriptions easy to follow with the presenter’s speech. In the edited condition, three out of four participants responded "No" when asked whether it was difficult to follow both the speaker and the inserted narration, indicating minimal cognitive interference. One participant answered "a little bit," noting that the timing could be confusing if the descriptions and speaker overlapped too closely.

\textit{Perceived Usefulness and Suggestions for Improvement.}
All four participants stated they would find this kind of support useful in live presentations or classroom settings. They suggested focusing on key elements like slide titles and image content, ensuring clarity and conciseness. One participant asked for more detailed slide descriptions, while another suggested adding short pauses before or after the narration for better separation from the presenter’s speech. These responses reflect enthusiasm for the approach as well as interest in future customization options.

\section{Design Implications and Technical Challenges}
Our findings point to compelling design opportunities for accessible slide narration, as well as important technical challenges for real-time deployment. Participants strongly favored passive, well-timed slide descriptions that enhanced their understanding without requiring additional effort. Descriptions of slide numbers, titles, and key visual elements made presentations more coherent and navigable, enabling participants to form mental models of the content—an experience rarely afforded by standard live talks. In live settings, one delivery option could be a delayed audio induction loop, enabling synchronized playback of edited narration to audience headsets without disrupting the presenter’s speech. Another challenge is selecting the most contextually relevant slide content to describe within the limited time available, ensuring clarity without overloading the listener. Finally, the social and timing effects of delayed narration—such as potential shifts in audience reactions—should be considered in deployment.

Translating this approach into a real-time system, however, presents several challenges. Identifying and removing filler speech or off-topic remarks without disrupting meaning requires context-aware models that can operate reliably across diverse speaking styles. Moreover, inserting slide descriptions at semantically appropriate points---not merely during silences---demands careful coordination with the presenter's pacing and intent. One promising direction is to adapt structured slide narration methods developed for offline settings, such as the SlideCho approach by Peng \etal~\cite{peng2021slidecho}, to dynamic, delay-buffered presentation streams.

\section{Conclusion and Future Work}

We present a novel delay-buffered narration approach for making live presentations more accessible to blind users. By leveraging short delays and trimming non-essential speech, our system enables passive, semantically aligned delivery of slide information. Our Wizard-of-Oz study showed that this method enhances slide comprehension without increasing cognitive load or requiring user input. Future work includes developing automated pipelines for disfluency removal, real-time slide content extraction, and narration alignment. We also plan to explore deployment within remote presentation platforms to support broader accessibility in academic and professional settings. Future studies should explore deploying this system in real-time environments, including classrooms and live events, to evaluate performance, user experience, and technical feasibility under real-world constraints.

\bibliographystyle{ACM-Reference-Format}
\bibliography{references}

\end{document}